\documentclass[aps,prl,twocolumn]{revtex4-2}

\usepackage{amsmath}
\usepackage{amsfonts}
\usepackage{amssymb}
\usepackage{graphicx}
\usepackage{bm}
\usepackage{color}
\usepackage{multirow}
\usepackage{lineno}
\usepackage{dsfont}
\usepackage{siunitx} 
\usepackage{lipsum}
\usepackage{array}
\usepackage{newtxtext,newtxmath}
\usepackage[T1]{fontenc}

\usepackage{verbatim}
\usepackage{mathtools}
\usepackage{empheq}

\usepackage[normalem]{ulem}  
\usepackage{cancel}

\definecolor{darkgreen}{rgb}{0.09, 0.55, 0.3}

\definecolor{darkred}{rgb}{0.8, 0.10, 0.1}

\newcommand{\bea}{\begin{eqnarray}}
\newcommand{\eea}{\end{eqnarray}}
\newcommand{\be}{\begin{equation}}
\newcommand{\ee}{\end{equation}}
\newcommand{\bes}{\begin{equation*}}
\newcommand{\ees}{\end{equation*}}
\newcommand{\bi}{\begin{itemize}}
\newcommand{\ei}{\end{itemize}}

\DeclareSymbolFont{usualmathcal}{OMS}{cmsy}{m}{n}
\DeclareSymbolFontAlphabet{\mathcal}{usualmathcal}

\newcolumntype{P}[1]{>{\centering\arraybackslash}p{#1}}
 
\newcommand{\pc}[1]{\ensuremath{\left(#1\right)}} 
\newcommand{\px}[1]{\ensuremath{\left\lbrace#1\right\rbrace}} 
\newcommand{\bra}[1]{\ensuremath{\left\langle#1\right\vert}} 
\newcommand{\ket}[1]{\ensuremath{\left\vert#1\right\rangle}} 
\newcommand{\md}[1]{\ensuremath{\left\vert#1\right\vert}}

\definecolor{bluedarkRL}{rgb}{0,0.3,0.79}

\definecolor{burgundy}{rgb}{0.5, 0.0, 0.13}
\definecolor{denim}{rgb}{0.08, 0.38, 0.74}
\definecolor{midnightgreen}{rgb}{0.0, 0.29, 0.33}
\definecolor{sienna}{rgb}{0.53, 0.18, 0.09}
\definecolor{sacramentostategreen}{rgb}{0.0, 0.34, 0.25}

\DeclareSIUnit\gauss{G}
\definecolor{Green}{rgb}{0,0.6,0.4}

\definecolor{BlueDijon}{RGB}{31,119,180}

\usepackage[normalem]{ulem}

\usepackage{xcolor}
\usepackage[%
  colorlinks=true,
  urlcolor=blue,
  linkcolor=blue,
  citecolor=bluedarkRL
]{hyperref}
\hypersetup{
colorlinks=true,
linkcolor=bluedarkRL,
citecolor=bluedarkRL,
urlcolor=gray}

\begin{document}

\title{
{Probing van der Waals interactions with halo state spectroscopy}}

\author{Julie Veschambre}
\thanks{These authors contributed equally to this work.}
\affiliation{Laboratoire Kastler Brossel, Coll\`ege de France, CNRS, ENS-Universit\'e PSL,
Sorbonne Universit\'e, 11 Place Marcelin Berthelot, 75005 Paris, France}
\author{Alexandre Journeaux}
\affiliation{Laboratoire Kastler Brossel, Coll\`ege de France, CNRS, ENS-Universit\'e PSL,
Sorbonne Universit\'e, 11 Place Marcelin Berthelot, 75005 Paris, France}
\author{Maxime Lecomte}
\affiliation{Laboratoire Kastler Brossel, Coll\`ege de France, CNRS, ENS-Universit\'e PSL,
Sorbonne Universit\'e, 11 Place Marcelin Berthelot, 75005 Paris, France}
\author{Alice Belmon}
\affiliation{Laboratoire Kastler Brossel, Coll\`ege de France, CNRS, ENS-Universit\'e PSL,
Sorbonne Universit\'e, 11 Place Marcelin Berthelot, 75005 Paris, France}

\author{Jean Dalibard}
\affiliation{Laboratoire Kastler Brossel, Coll\`ege de France, CNRS, ENS-Universit\'e PSL,
Sorbonne Universit\'e, 11 Place Marcelin Berthelot, 75005 Paris, France}
\author{Raphael Lopes}
\email{raphael.lopes@lkb.ens.fr}
\affiliation{Laboratoire Kastler Brossel, Coll\`ege de France, CNRS, ENS-Universit\'e PSL,
Sorbonne Universit\'e, 11 Place Marcelin Berthelot, 75005 Paris, France}


\author{Charbel Karam}
\thanks{These authors contributed equally to this work.}
\affiliation{Universit\'e Bourgogne Europe, CNRS, Laboratoire Interdisciplinaire Carnot de
Bourgogne ICB UMR 6303, 21000 Dijon, France}
\author{Maxence Lepers}
\email{maxence.lepers@u-bourgogne.fr}
\affiliation{Universit\'e Bourgogne Europe, CNRS, Laboratoire Interdisciplinaire Carnot de
Bourgogne ICB UMR 6303, 21000 Dijon, France}

\author{Olivier Dulieu}
\affiliation{Universit\'e Paris-Saclay, CNRS, Laboratoire Aim\'e Cotton, 91400 Orsay, France}

\begin{abstract}
{
Magnetic lanthanide atoms are central to the study of dipolar quantum gases, yet their two-body interaction still lacks a quantitative microscopic description. Their collisions involve many strongly coupled molecular channels, and the strength of the anisotropic van der Waals interaction that couples them is uncertain by more than one order of magnitude. Using bound-state spectroscopy of $^{162}$Dy$_2$ at magnetic fields between 0 and 30~G, we identify an open-channel-dominated halo state. This state, whose magnetic moment differs from that of the free atom pair by only $0.5\,\%$, reaches threshold near 22~G, where it produces a broad loss resonance. Our coupled-channel calculations show that a small anisotropy, consistent with recent atomic-structure predictions, is sufficient to reproduce its binding energy over the full field range. The field dependence of the energy of this state further implies that the computed background scattering length is not constant but increases with magnetic field, in line with previously reported values.}
\end{abstract}

\maketitle

{
Strongly dipolar gases of dysprosium and erbium provide a versatile platform for many-body physics with long-range interactions~\cite{Chomaz2023}, enabling the observation of quantum droplets~\cite{Kadau2016, FerrierBarbut2016, Schmitt2016, Chomaz2016} and supersolids~\cite{Tanzi2019, Bottcher2019PRX, Chomaz2019, Norcia2021, Biagioni2024}, as well as the realization of extended Hubbard models~\cite{Baier2016, Su2023}. The electronic structure that makes these atoms so attractive also makes their two-body interaction exceptionally complex. Their open $4f$ shell carries both a large magnetic moment, which gives rise to a strong magnetic dipole-dipole interaction, and a large orbital angular momentum, which makes the van der Waals interaction anisotropic~\cite{Kotochigova2011, Petrov2012}. Both interactions couple many molecular channels with different Zeeman states and partial waves, giving rise to dense Feshbach spectra with chaotic level statistics~\cite{Baumann2014, Frisch2014, Maier2015, Khlebnikov2019, Veschambre2026}.}

\begin{figure*}[t!]
    \centering
    \includegraphics[width=\textwidth]{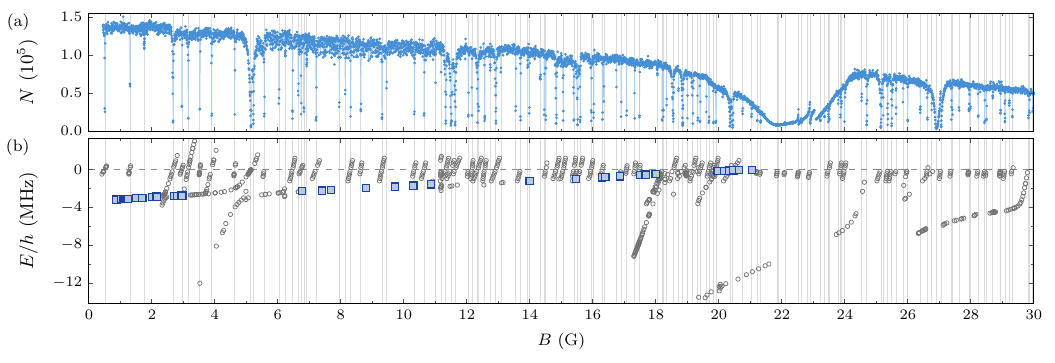}
\caption{
{Overview of the $^{162}$Dy Feshbach spectrum and bound-state spectroscopy. 
Upper panel: atom-loss spectra used to locate the Feshbach resonances,  recorded with a magnetic-field step of 6~mG. Vertical gray lines indicate resonance poles extracted from the loss features. 
Lower panel: spectroscopy of weakly bound $^{162}$Dy$_2$ molecular states, showing the energy $E/h$ relative to the dissociation threshold as a function of magnetic field. 
Each molecular branch is associated with a different Feshbach resonance and has its own differential magnetic moment. 
Most closed-channel molecular states are probed in the near-threshold range $\md{E/h}<1~{\rm MHz}$. 
Filled blue squares: open-channel-dominated (halo) state studied in this work.}}
    \label{figFFRscan}
\end{figure*}

{A quantitative description of these spectra requires reliable interaction potentials. For dysprosium, the focus of this work, \emph{ab initio} Dy$_2$ potentials are not accurate enough to predict near-threshold observables: a change of only $\sim 1\,\%$ in the well depth is enough to add or remove a bound state~\cite{Petrov2012,Li2026}. The short-range interaction is therefore usually parameterized, and the near-threshold properties are largely determined by the long-range coefficients. At long range, the van der Waals interaction contains an isotropic term $-C_{6}^{\rm iso}/R^6$ and an anisotropic term of strength $C_{6}^{\rm ani}$~\footnote{{Here $C_{6}^{\rm iso} = C_{6,00}$ and $C_{6}^{\rm ani} = C_{6,20} = C_{6,02}$, where the indices of $C_{6,k_1k_2}$ give the rank of the angular dependence associated with each atom. The coefficient $C_{6,00}$ arises from the scalar polarizabilities of both atoms, whereas $C_{6,20}$ involves the tensor polarizability of one atom, which is nonzero because the open $4f$ shell makes its electron cloud non-spherical. The numerical values of these coefficients depend on conventions that differ between references; we give them in atomic units, $1~\mathrm{a.u.} = E_\mathrm{h} a_0^6$, with $E_\mathrm{h}$ the Hartree energy and $a_0$ the Bohr radius.}}. The anisotropic term, which couples molecular channels at intermediate interatomic distances, shapes the Feshbach spectra of lanthanide atoms and is expected to contribute to inelastic spin-exchange collisions~\cite{Lecomte2025, Lafforgue2026}. Because it is related to the atomic tensor polarizability, $C_{6}^{\rm ani}$ also provides a benchmark for atomic-structure calculations of Dy~\cite{Li2017, Chalopin2018, Ravensbergen2018b, Kreyer2021, Bloch2024, Journeaux2026b}. Yet its value remains strongly debated. Predictions of $C_{6}^{\rm iso}$ agree within about $20\,\%$, ranging from $1873$ to $2273$~a.u.~\cite{Petrov2012, Li2017, Li2026, Karam2026b}, whereas those of $|C_{6}^{\rm ani}|$ range from about $3$ to $45$~a.u.~\cite{Kotochigova2011, Petrov2012, Li2017, Maier2015, Li2026, Karam2026b}, \emph{i.e.} over more than one order of magnitude~\footnote{{References~\cite{Petrov2012, Maier2015} characterize the anisotropy by the spread $\Delta C_6$ of the $C_6$ coefficients of the molecular potentials rather than by $C_{6}^{\rm ani}$. To compare with these works, we assume that $\Delta C_6$ is proportional to $|C_{6}^{\rm ani}|$, with the ratio $\Delta C_6/|C_{6}^{\rm ani}| \simeq 4.2$ obtained in the calculations of Ref.~\cite{Karam2026b}. The value $\Delta C_6 = 188$~a.u.\ of Ref.~\cite{Maier2015} then corresponds to $|C_{6}^{\rm ani}| \simeq 45$~a.u.}}. This spread arises because $C_{6}^{\rm ani}$ results from a near-cancellation of large contributions, which makes it much harder to compute than $C_{6}^{\rm iso}$~\cite{Karam2026b}. Experimental constraints are therefore needed.}

Weakly bound halo states, whose size exceeds the van der Waals length, offer a natural probe of the interaction potential at large interatomic distances \cite{ChinRMP10}. Their wave functions lie almost entirely outside the short-range region, so that their energies depend mainly on the van der Waals and dipolar interactions. Such states have been observed in $^{164}$Dy~\cite{Maier2015b}, but identifying them among the many closed-channel states is not straightforward. Atom-loss spectroscopy, the standard tool for locating Feshbach resonances, has mapped the Feshbach spectra of lanthanides in detail, but it only gives the magnetic fields at which molecular states cross threshold and reveals little about their nature. Bound-state spectroscopy, although experimentally more demanding, measures the energies of these states away from threshold; the slope of their field dependence yields the differential magnetic moment $\delta\mu$ of each state relative to the incoming atom pair. A value of $\delta\mu$ close to zero signals a state dominated by the entrance channel, as expected for a $s$-wave halo state~\cite{Maier2015b}.

{In this Letter, using bound-state spectroscopy of $^{162}$Dy$_2$, we identify such a halo state, whose magnetic moment is very close to that of the incoming atom pair. Coupled-channel calculations confirm that this state is dominated by the open channel.
A simple perturbative argument accounts for its small but nonzero differential magnetic moment through the dipolar coupling with nearby spin and orbital channels, which makes the van der Waals coefficient of the entrance channel effectively field dependent. As a consequence, the background scattering length of Dy should vary with magnetic field, as observed in Er~\cite{Patscheider2022}. Our coupled-channel model, which includes the dipole-dipole interaction, the isotropic and anisotropic van der Waals interactions, and a single short-range parameter, reproduces the field dependence of this state over the entire range where it is bound. Since this dependence is sensitive to $C_{6}^{\rm ani}$, we finally compare our measurements with calculations spanning the values found in the literature and discuss the extent to which they constrain this coefficient.}

We first locate the Feshbach resonances by atom-loss spectroscopy. We prepare non-degenerate samples of $1.5\times10^5$ $^{162}$Dy atoms at a temperature of $350$~nK, spin-polarized in the lowest Zeeman state \ket{J=8, m_J=-8}~\cite{Veschambre2026}, and measure the remaining atom number after holding the sample at a given magnetic field for typically \SI{500}{\milli\second}. Near a Feshbach resonance, two- and three-body recombination processes lead to enhanced losses~\cite{Lecomte2024}, as shown in Fig.~\ref{figFFRscan}. From these loss features, recorded with a field step of $6$~mG, we extract the positions $B_0$ of 129 resonances between $0$ and $30$~G. Of particular interest for this work is the broad loss feature near $22$~G~\cite{Lucioni2018}, {where the halo state reaches the dissociation threshold.}

We then perform bound-state spectroscopy of the molecular states associated with these resonances, using a time-modulated, spin-dependent optical light shift~\cite{Journeaux2026, Veschambre2026}. The laser polarization is chosen such that the spin-polarized open channel is nearly insensitive to the light, whereas molecular states, through their admixture of other spin components, experience a light shift proportional to the intensity. Modulating the intensity at frequency $f_\mathrm{mod}$ thus drives transitions between the atom pair and a molecular state, {leading to atom loss when $h f_\mathrm{mod} = |E|$. This yields the energy $E$ of the molecular state relative to the dissociation threshold, both for bound states below threshold and for quasi-bound states above it~\cite{ChinRMP10}. Since only $|E|$ is measured, the sign of $E$ is assigned from the position of the field relative to the corresponding resonance pole $B_0$.} Repeating this measurement at different magnetic fields gives the near-threshold dispersion $E(B)$ of the molecular state associated with each resonance.

The broad loss feature centred at \SI{21.85}{\gauss}, with a full width at half maximum of \SI{1.35}{\gauss}, is associated with a molecular state whose energy varies only slowly with magnetic field (filled blue squares in Fig.~\ref{figFFRscan}), in contrast with the rapidly varying energies of the other molecular states. Since this state undergoes several crossings and avoided crossings with other molecular states, we retain only the 43 measurements lying clearly outside these regions. A linear fit to these points yields a differential magnetic moment $\delta\mu = 0.108(3)\,\mu_\mathrm{B}$, \emph{i.e.} \ only $0.54\,\%$ of the magnetic moment of the open channel, $2 g_J J \mu_\mathrm{B} \simeq 19.9\,\mu_\mathrm{B}$. By comparison, molecular states belonging to other Zeeman manifolds differ from the incoming atom pair by at least $g_J \mu_\mathrm{B} \simeq 1.24\,\mu_\mathrm{B}$. Such a small differential magnetic moment suggests that this state is dominated by the open channel, as we confirm below with {coupled-channel} calculations. 
We therefore attribute this broad loss feature to the last bound state of the entrance channel reaching threshold, i.e., to a zero-energy resonance of predominantly open-channel character.

{A simple perturbative argument illustrates how the entrance channel potential acquires a field dependence.} The magnetic dipole-dipole interaction between two atoms $a$ and $b$ can be written as a scalar product of two rank-two tensor operators, one acting on the spin degrees of freedom and the other on the relative orbital motion,
\be
V_{\rm dd}(\mathbf r)
=
-\frac{\alpha}{r^3}
\sum_m (-1)^m {\mathcal J}^{(2)}_{-m} {\mathcal U}^{(2)}_m  \ .
\ee
Here ${\mathcal J}^{(2)} = \pc{{\bf J}_a \otimes {\bf J}_b}^{(2)}$ is formed from the two rank-one spin operators ${\bf J}_a$ and ${\bf J}_b$, while $\mathcal U^{(2)} = \pc{{\bm u} \otimes {\bm u}}^{(2)}$ acts on the relative motion, with ${\bm u}={\bm r}/r$ and ${\bm r}={\bm r}_a-{\bm r}_b$. 
We define $\alpha=(3/8)^2\hbar^2 a_{\rm dd}/M$, where $M$ is the atomic mass and $a_{\rm dd}=M \mu_0(g_J \mu_{\rm B} J)^2/(12\pi \hbar^2)=129~a_0$ {is the dipolar length of} $^{162}$Dy, of the same order of magnitude as the van der Waals length $\ell_{\rm vdW}\sim 80\ a_0$~{\cite{Maier2015,Li2017}}. 
Because of its rank-two angular dependence, $V_{\rm dd}$ couples partial waves with $\Delta \ell=0,\pm2$. 
The open-channel state
\be
\ket{o}=\ket{m_{J,1}=-8,m_{J,2}=-8,\ell=0}
\ee
{is therefore coupled only to the three $\ell=2$ channels}
\begin{align}
\ket{c_0}&=\ket{m_{J,1}=-8,m_{J,2}=-8,\ell=2} \ ,\nonumber \\
\ket{c_1}&=\px{ \ket{m_{J,1}=-8,m_{J,2}=-7,\ell=2}}_+  \ , \nonumber \\
\ket{c_2} & = \ket{m_{J,1}=-7,m_{J,2}=-7,\ell=2} \ ,
\end{align}
where $\px{}_+$ denotes the symmetrized two-particle spin state. {In each of these channels, the change in the spin projection is compensated by that of the orbital projection $m_\ell$, so that the total projection is conserved.}

{
We treat this coupling perturbatively by eliminating the channels $\ket{c_n}$ ($n=0,1,2$) to second order in $V_{\rm dd}$. Their energies relative to $\ket{o}$, $\Delta E_n(B,r) = n g_J\mu_B B + 6\hbar^2/(M r^2)$, are the sum of the Zeeman and $\ell=2$ centrifugal energies. The perturbative treatment is valid at sufficiently large interparticle distances, $r\gg a_{\rm dd}$, where $\Delta E_n(B,r) \gg \md{\bra{c_n} V_{\rm dd} \ket{o}}$.}
The coupling between \ket{o} and \ket{c_0} gives the known dipolar correction $-{C_4}/{r^4}$~\cite{Avdeenkov2002,Bohn2009,Maier2015b,Lecomte2025}.
This scaling follows directly from second-order perturbation theory: the squared dipole-dipole matrix element scales as $(1/r^3)^2$, while the energy denominator is set by the $\ell=2$ centrifugal barrier, which scales as $1/r^2$. 
More relevant to the present work, the coupling to $\ket{c_1}$ and $\ket{c_2}$, which belong to different Zeeman multiplicities, produces an additional correction of the form $-{C_6(B)}/{r^6}$.
Here the $1/r^6$ scaling arises because, in the relevant regime, the energy denominator is dominated by the Zeeman splitting and is therefore independent of $r$~\footnote{
Here we assume that the Zeeman energy dominates over the centrifugal contribution in the energy denominator. 
For the $\ell=2$ channels this requires $g_J\mu_B B \gg 6\hbar^2/(M r^2)$, which is already satisfied for fields of a few gauss when evaluated at distances $r\gtrsim a_{\rm dd}$.
}.
The corresponding coefficient is
\be
C_6(B)=
\frac{459}{320}
\pc{\frac{\hbar^2 a_{\rm dd}}{M}}^2
\frac{1}{g_J \mu_B B} \ .
\ee
This field-dependent van der Waals term is the magnetic analog of the field-induced corrections to the interaction potential of polar molecules~\cite{Avdeenkov2002}.
{As a consequence, the bound states of the entrance channel acquire a magnetic-field dependence. Since $C_6(B)$ decreases with increasing field, the entrance channel potential becomes less attractive and its bound states move toward threshold, consistent with the observed decrease of the binding energy.}


\begin{figure*}
    \centering
    \includegraphics[width=\textwidth]{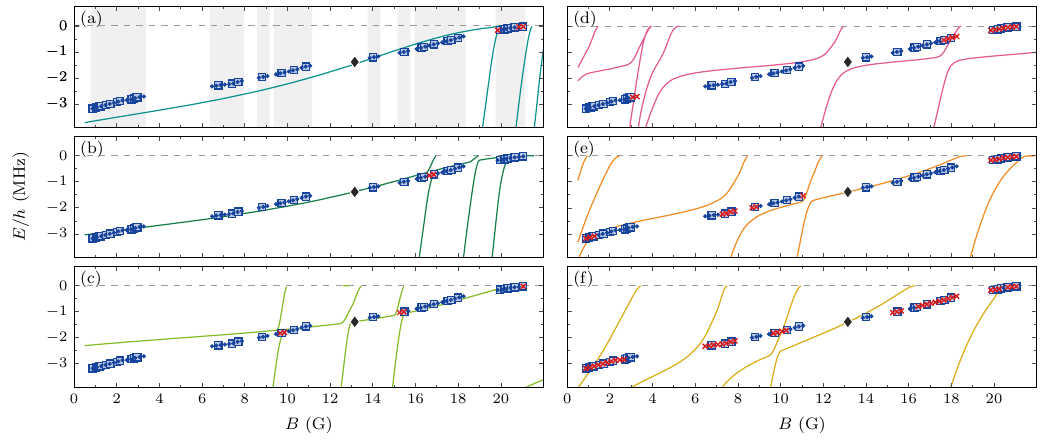}
\caption{Comparison between the measured energies of the open-channel-dominated state and
coupled-channel calculations for six values of the anisotropy scaling factor $k$, with
$C_{6}^{\rm ani} = k \times (-5.205)$~a.u.
Left column: $C_{6}^{\rm iso} = 2250$~a.u., with
(a)~$k = 0.5$, $C_{12}=2.679005\times 10^{8}$~a.u., (b)~$k = 0.625$, $C_{12}=2.681253\times 10^{8}$~a.u. and (c)~$k = 0.95$, $C_{12}=2.68691\times 10^{8}$~a.u..
Right column: $C_{6}^{\rm iso} = 2003$~a.u., with
(d)~$k = 8.1$, $C_{12}=2.64444\times 10^{8}$~a.u., (e)~$k = 8.65$, $C_{12}=2.65157\times 10^{8}$~a.u. and (f)~$k = 8.95$, $C_{12}=2.65305\times 10^{8}$~a.u..
In each column, the middle panel corresponds to the smallest RMS deviation, and the
outer panels to values of $k$ on either side with comparable RMS deviations
(see Fig.~\ref{fig:bestk}).
Lines: calculated bound-state energies, computed every $0.5$~G and interpolated in $B$
(Akima interpolation); only bound states ($E<0$) are shown.
Squares: measured energies (same data as in Fig.~\ref{figFFRscan}).
Small symbols: comparison points, obtained by interpolating the measurements in the same
way and resampling them on a $0.2$~G grid. Blue circles enter the RMS deviation; red
crosses are excluded for the given $k$. Diamond: point used for the calibration of $C_{12}$ (see text).
Gray bands in (a): the eight field windows containing the comparison points, identical
for all panels.}
\label{fig:magnetic_moment}
\end{figure*}

A quantitative comparison with experiment requires a coupled-channel treatment including all relevant interactions in the Hamiltonian. The resulting potential-energy curves depend intrinsically on the magnetic field $B$, while the numerical accuracy is controlled by the basis size and assessed through convergence tests.
Here we focus our analysis on this open-channel-dominated bound state. 
The interaction Hamiltonian includes the Zeeman, magnetic dipole-dipole, isotropic and anisotropic van der Waals interactions, {the latter two being} parameterized by the coefficients $C_{6}^{\rm iso}$ and $C_{6}^{\rm ani}$.  The short-range interaction is represented by a single isotropic repulsive term, $C_{12}/R^{12}$. Following earlier work, this simplified model exploits the largely spectator role of the $4f$ electrons in chemical bonding that is mainly mediated by the fully occupied 6s shell electrons leading to rather weak and isotropic bonding \cite{TiesingaNJP21} as in Yb$_2$ \cite{Wang1998,Visentin_2021}. 
The Hamiltonian is represented in a fully coupled angular-momentum basis $| j_1 j_2, j_{12}, \ell, J M_J\rangle$.
The angular momenta $j_1$ and $j_2$ of the two atoms are coupled to $j_{12}$, which is in turn coupled to the partial wave $\ell$ to give the total angular momentum $J$ of the Dy$_2$ complex, with projection $M_J$ on the magnetic-field axis. We include even partial waves up to $\ell = 4$, which yields 14 basis functions in the $M_J = -16$ subspace, with $J = 16,\ldots,20$ and the appropriate inversion and particle-exchange symmetries; convergence with respect to $\ell_\mathrm{max}$ is discussed in Ref.~\cite{Karam2026b}. The bound states of the resulting 14 coupled channels are computed with a mapped Fourier-grid Hamiltonian (MFGH) method~\cite{Kokoouline1999, Kokoouline2000, Willner2004}, which is well suited to weakly bound states extending far into the long-range region. {We use a radial grid extending from $r_{\min} = 5.5\,a_0$ to $r_{\max} = 10\,000\,a_0$ with an adaptive step size mapping the interaction potentials.} In contrast to previous implementations~\cite{Maier2015, Augustovivcova2018, Makrides2018}, the Hamiltonian is diagonalized independently at each magnetic field, which allows direct calculations over the full experimental field range without introducing a basis of discretized zero-field continuum states.

The model thus contains three adjustable parameters, $C_{12}$, $C_{6}^{\rm iso}$ and $C_{6}^{\rm ani}$. Since the isotropic and anisotropic coefficients are obtained together from the same atomic properties, we do not vary them independently but consider two families of values taken from the literature. We write $C_{6}^{\rm ani} = k\,\bar C^\mathrm{ani}_{6}$, with the reference value $\bar C^\mathrm{ani}_{6} = -5.205$~a.u.~\cite{Karam2026b}. The first family uses $C_{6}^{\rm iso} = 2250$~a.u.~\cite{Karam2026b} and values of $k$ close to unity, a range that includes the anisotropies of Ref.~\cite{Karam2026b} ($k = 1$) and of Ref.~\cite{Li2017} ($k \simeq 0.63$). The second family uses $C_{6}^{\rm iso} = 2003$~a.u.\ and $k \approx 8.5$, corresponding to the coefficients used in Refs.~\cite{Maier2015, Li2026}. {For each pair $(C_{6}^{\rm iso}, C_{6}^{\rm ani})$, the short-range coefficient $C_{12}$ is fixed by requiring the calculation to reproduce the measured binding energy of the bound level of dominant $s$-wave entrance-channel character at $B = 13.15$~G (see Fig.~\ref{fig:magnetic_moment}). The comparison with our data therefore effectively depends on the two van der Waals coefficients only.}
Further details on the theoretical framework, numerical implementation, calibration procedure, and convergence analysis are given in the End Matter and in Ref.~\cite{Karam2026b}.

Figure~\ref{fig:magnetic_moment} compares the experimental measurements with the calculated bound states for three values of $k$ in each family. For $C_{6}^{\rm iso} = 2250$~a.u.\ and $k = 0.625$, a single calculated state qualitatively follows the open-channel branch over the full field range (Fig.~\ref{fig:magnetic_moment}b). For $k=0.5$, the corresponding state {agrees only partly} with our measurements above $\sim 14$~G (Fig.~\ref{fig:magnetic_moment}a). {For} $k = 0.95$ good agreement is found down to $\sim 10$~G but {the calculated state is} too shallow at low field, by about $0.9$~MHz at $0.9$~G (Fig.~\ref{fig:magnetic_moment}c). For $C_{6}^{\rm iso} = 2003$~a.u., no single calculated state follows the branch over the full range: the corresponding state is fragmented by avoided crossings with closed-channel states, so that the measurements are reproduced only piecewise for $k = 8.65$ (Fig.~\ref{fig:magnetic_moment}e) and not at all for $k = 8.1$ nor $8.95$ (Fig.~\ref{fig:magnetic_moment}d,f). In all cases, the calculations also predict avoided crossings with steep closed-channel states that do not coincide with those observed experimentally. This is expected, since these closed-channel states involve higher partial waves and are not converged for $\ell_\mathrm{max} = 4$~\cite{Karam2026b}, whereas the open-channel-dominated state, of predominantly $s$-wave character, is converged. We now quantify these comparisons.

\begin{figure}
    \centering
    \includegraphics[width=\columnwidth]{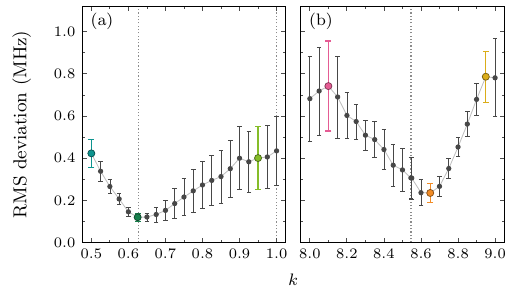}
\caption{RMS deviation between the measured open-channel branch and the coupled-channel
calculations as a function of the anisotropy scaling factor $k$, with
$C_{6}^{\rm ani} = k \times (-5.205)$~a.u.,
(a)~for $C_{6}^{\rm iso} = 2250$~a.u., in steps of $0.025$, and
(b)~for $C_{6}^{\rm iso} = 2003$~a.u., in steps of $0.05$.
Points: RMS deviation over the $N$ comparison points retained for each $k$ (see {End Matter});
$N$ ranges from 50 to 56 in (a) and from 12 to 48 in (b).
Error bars: standard deviation of the block bootstrap described in the {End Matter}; the
uncertainty propagated from the measurement uncertainties is below $10$~kHz.
Colored points: values of $k$ shown in Fig.~\ref{fig:magnetic_moment}, with the same
colors.
Dotted lines: $k = 1$ and $k = 0.628$ in (a), from Ref.~\cite{Li2017, Karam2026b}, and $k = 8.55$ in (b),
the anisotropy used in Ref.~\cite{Maier2015}.}
\label{fig:bestk}
\end{figure}

To compare the different values of $k$ quantitatively, we compute the root-mean-square (RMS) deviation between measured and calculated energies, restricted to the regions where the comparison is meaningful (see End Matter). 
Figure~\ref{fig:bestk} shows the RMS deviation as a function of $k$ for both families. For $C_{6}^{\rm iso} = 2250$~a.u.\ (Fig.~\ref{fig:bestk}a), the RMS deviation {reaches its minimum}, $0.120(18)$~MHz, at $k = 0.625$, close to the anisotropy of Ref.~\cite{Li2017}. {In contrast,} $k = 1$, the value of Ref.~\cite{Karam2026b}, yields $0.44(16)$~MHz, the difference arising mainly from the low-field data below $3.3$~G. For $C_{6}^{\rm iso} = 2003$~a.u.\ (Fig.~\ref{fig:bestk}b), the RMS deviation reaches a minimum of $0.236(44)$~MHz near $k = 8.65$, close to the anisotropy used in Ref.~\cite{Maier2015} ($k \approx 8.55$, for which we find $0.31(10)$~MHz). This minimum is, however, evaluated on fewer points, because the denser avoided crossings predicted at large $k$ exclude larger field ranges from the comparison.

Given these limitations, our data do not allow us to discriminate unambiguously between the two families. {They nevertheless support} two conclusions. First, a small anisotropy, as predicted by recent atomic-structure calculations~\cite{Li2017, Karam2026b}, accounts for the magnetic-field dependence of the open-channel-dominated state over the full field range: the large anisotropy previously invoked to describe dysprosium Feshbach spectra~\cite{Maier2015} {therefore does not appear} to be required by our data. Second, since the last bound state of the entrance channel depends on magnetic field, the background scattering length does too. The binding energy of this state evolves from about 3~MHz below \SI{1}{\gauss} to zero at \SI{21.8}{\gauss}, and the scattering length is expected to {increase accordingly with the field}. This provides a plausible explanation for the spread of background scattering lengths reported for $^{162}$Dy, from $122$--$136\,a_0$ around \SI{1.5}{\gauss}~\cite{Tang2015, Lecomte2025} to $140\,a_0$ near \SI{5}{\gauss}~\cite{Bottcher2019} and $220\,a_0$ above \SI{6}{\gauss}~\cite{Lucioni2018}. 
{Our preliminary coupled-channel scattering calculations support this picture. For the first family ($C_6^{\rm iso} = 2250$~a.u., $k = 0.625$), we obtain $a \approx 110$, $124$ and $270\,a_0$ at $1.5$, $5$ and $18$~G, respectively, in reasonable agreement with the measured values quoted above. For the second family ($C_6^{\rm iso} = 2003$~a.u., $k = 8.65$), which reproduces the energy of the open-channel-dominated state almost as well (Fig.~\ref{fig:bestk}), we obtain instead $a \approx -82$, $92$ and $41\,a_0$ at the same fields. In a single-channel picture, the binding energy of the last bound state would fix the scattering length~\cite{ChinRMP10}, almost independently of $C_6^{\rm iso}$. We therefore attribute this large difference to the stronger coupling to closed channels induced by a large anisotropy, which modifies the background scattering length without significantly shifting the open-channel-dominated state. More generally, our results show that in strongly dipolar lanthanides the background scattering length should not be regarded as a constant, but as a smooth function of magnetic field on top of which the dense set of narrow Feshbach resonances is superimposed. A detailed analysis will be presented in a future study~\cite{Karam2027}.}

{Tracking a second halo state would provide an independent test. Figure~\ref{figFFRscan} shows a molecular state near $-12$~MHz at \SI{20}{\gauss} whose field dependence progressively flattens toward \SI{30}{\gauss}, its differential magnetic moment decreasing from about $1.1\,\mu_\mathrm{B}$ to about $0.4\,\mu_\mathrm{B}$, as expected for the next, more deeply bound state of the entrance channel~\cite{Karam2026b}. When this state reaches threshold, it should produce the next broad resonance. With $C_{12}$ fixed by the first state, our model predicts its position without adjustable parameters: near \SI{136}{\gauss} for the first family ($C_6^{\rm iso} = 2250$~a.u., $k = 0.625$) and near \SI{143}{\gauss} for the second ($C_6^{\rm iso} = 2003$~a.u., $k = 8.65$)~\footnote{{In the calculations, we identify this state near threshold with the same criterion as in the End Matter, i.e., as the state whose energy varies by less than $0.5$~MHz/G.}}. Both fields lie well beyond the \SI{30}{\gauss} accessible with our current setup. Locating this resonance could discriminate between the two families and further constrain $C_{6}^{\rm ani}$.}

\vspace{0.5cm}

\textit{Acknowledgments---}We are grateful to the members of the Bose--Einstein condensate team at LKB for helpful discussions. Calculations have been performed using HPC resources from DNUM CCUB (Centre de Calcul de l’Université de Bourgogne). This project was provided with computing HPC and storage resources by GENCI at IDRIS thanks to the grant 2026-AD010917631 on the supercomputer Jean Zay’s CSL partition. 
This research was funded, in part, by the Agence Nationale de la Recherche (ANR) under projects \href{https://doi.org/10.67599/ANR-20-CE30-0024}{ANR-20-CE30-0024} and \href{https://doi.org/10.67599/ANR-24-CE30-7961}{ANR-24-CE30-7961}. This work was also supported by the Région Île-de-France within the framework of DIM QuanTiP. For the purpose of open access, the authors have applied a CC-BY public copyright licence to any Author Accepted Manuscript (AAM) version arising from this submission.

\bibliography{bib.bib}

\clearpage

\section*{End Matter}
{
\section{Procedure to determine the root-mean-square deviation}
We start from the 43 measurements lying outside the observed crossings for which local energy variations with magnetic field remain below $0.5$~MHz/G. (i) To compensate for the uneven field sampling, the remaining energies are Akima-interpolated and resampled on a uniform $0.2$~G grid, keeping only grid points within $0.3$~G of a measurement, which yields 58 comparison points (small circles in Fig.~\ref{fig:magnetic_moment}). We group these values into eight separate field windows ($0.9$--$3.3$, $6.5$--$7.9$, $8.7$--$9.1$, $9.5$--$11.1$, $13.9$--$14.3$, $15.3$--$15.7$, $16.1$--$18.3$ and $19.9$--$21.1$~G) shown as grey bands in Fig.~\ref{fig:magnetic_moment}. The gaps between windows correspond either to the regions of observed crossings, where no measurement was retained, or to intervals larger than $0.6$~G between consecutive measurements. (ii) The calculated energies are interpolated in the same way, and at each comparison point the calculated state closest in energy is selected; magnetic fields where this state varies faster than $0.5$~MHz/G, i.e.\ near a calculated avoided crossing, or lies above threshold are discarded from the comparison (red crosses in Fig.~\ref{fig:magnetic_moment}). (iii) The RMS deviation is computed over the $N$ remaining points. Its uncertainty is estimated with a block bootstrap: since neighbouring comparison points are strongly correlated, we resample the eight field windows containing comparison points, drawn at random with replacement, recompute the RMS deviation, repeat this $10^4$ times, and use the standard deviation of the resulting distribution as the uncertainty. This uncertainty reflects how much the RMS deviation depends on which field ranges are included in the comparison; the contribution of the measurement uncertainties, below $10$~kHz, is negligible. }

{\section{Calibration procedure}
The procedure is detailed in Ref.~\cite{Karam2026b}; we quote here only the resulting coefficients. The short-range coefficient is calibrated separately for each pair $(C_{6}^{\rm iso}, k)$. Matching the energy of the last bound level of dominant $s$-wave entrance-channel character to its measured value at $B = 13.15$~G yields $C_{12} = 2.68784 \times 10^{8}$~a.u.\ for $k = 1$ and $C_{12} = 2.65078 \times 10^{8}$~a.u.\ for $k \simeq 8.5$. The calibration is carried out explicitly at $k = 0.5$, $0.6$, $0.7$, $0.8$, $0.9$, $1$ for the first family and at $k = 8$, $8.25$, ${\simeq}8.5$, $8.75$, $9$ for the second; for the intermediate values of $k$ reported here, $C_{12}$ is obtained by interpolating these results, which avoids the numerical costs of repeating the full calibration at every $k$.}

\end{document}